\documentclass[a4paper, 12pt, twoside]{article}
\input{JADTstyle.cls}

\title{\fontsize{18}{21.6}\textbf{Web Automatic Investigator (WAI):\\ an Agentic Framework for Regulatory Multimodal Analysis of Web Contents}}

\author[1]{Andrea Coletta}
\author[2]{Miriam Corrado}
\author[2]{Gabriele De Capoa}
\author[1]{Oliver Giudice}
\author[1]{Alessandro Maggi}
\author[1]{Marco Mori}
\author[1]{Anna Russo Russo}
\author[2]{Valerio Signore}

\affil[1]{Directorate General for Information Technology}
\affil[2]{Directorate General for Consumer Protection and Financial Education

Banca d'Italia $-$ [firstname].[lastname]@bancaditalia.it\footnote{Views and opinions are those of the authors and do not necessarily reflect the official policy or position of Banca d’Italia. Authors listed in alphabetical order.}}

\date{\vspace*{-3em}}

\begin{document}

\maketitle

\fancyhead[CE]{\textsc{\footnotesize{Coletta, Corrado, De Capoa, Giudice, Maggi, Mori, Russo Russo, Signore}}}
\fancyhead[CO]{\textsc{\footnotesize{Web Automatic Investigator (WAI): an Agentic Framework for Regulatory Multimodal Analysis of Web Contents}}}

\selectlanguage{english} 

\setlength{\parindent}{\z@}
\setlength{\baselineskip}{11pt}


\vspace*{2pt}
\abstract*{Abstract}

\begin{footnotesize}{
The increasing adoption of Artificial Intelligence (AI) into Supervisory Technology (SupTech) has significantly transformed and accelerated many supervisory activities; yet, several tasks still require supervisors to manually inspect financial products and directly interact with financial institutions.
Among these tasks, the assessment of institutional websites for regulatory compliance and usability remains largely manual, with supervisors navigating hundreds of websites using predefined regulatory checklists.
Although data-driven solutions have been proposed for related SupTech applications, their applicability is limited by the dynamic and interactive nature of this inspection process, and by the heterogeneity of institutional websites.
To address this gap, we introduce the Web Automatic Investigator (WAI), an agentic AI framework developed at the Central Bank of Italy that autonomously navigates, extracts information, and analyzes institutional websites in accordance with a supervisory checklist.
Our approach consists of two main stages: first, the system navigates the target website to extract all available information and build a global representation; then, a set of agentic pipelines analyzes the extracted data and dynamically interacts with the website to address all items of the checklist. 
Empirical results, validated through end-user testing, show that our framework effectively supports supervisors by providing accurate quantitative compliance indicators and qualitative evidence (e.g., screenshots), thereby significantly speeding-up the compliance assessment of institutional websites.
}\end{footnotesize}

\vspace*{8pt}{\textbf{Keywords:}} \begin{footnotesize}
{Information Retrieval, WebGraph, Website analysis, LLM, Multimodal LLM, Agentic AI, SupTech.}
\end{footnotesize}
\vspace*{-10pt}

\setlength{\parskip}{6pt}
\setlength{\baselineskip}{14pt}

\section{Introduction}
During the past decade, the financial industry has undergone a major digital transformation, with banks and financial institutions now conducting most of their operations digitally~\citep{tanda2019fintech}.
In this context, the websites of financial entities have become increasingly central, not only for the daily operations of customers but also as repositories of product information, legal disclosures, transparency documentation, and complaint procedures.
%


As a consequence, institutional websites have become an increasingly important priority for banking supervision. In particular, Central Banks have focused on the assessment of institutional websites of financial entities to check for regulatory compliance and usability.
%
The assessment of a website is typically carried out manually, using a structured checklist that includes all relevant requirements, covering both compliance and usability dimensions. For instance, usability criteria may include verifying whether contact information is provided, while compliance criteria may require checking adherence to specific European regulations governing disclosure and transparency obligations.

Although the increasing adoption of Artificial Intelligence (AI) in Supervisory Technology (SupTech) has significantly transformed and accelerated many supervisory functions~\citep{barasa2024state}, the website inspection process, among several other tasks, still relies almost entirely on manual work by supervision experts and direct interaction with financial entities.
In particular, website assessment requires supervisors to periodically analyze a large number of websites, ranging from a few dozens to several hundreds.
Indeed, while data-driven SupTech solutions exist, the heterogeneity of institutional websites, together with the interactive and multimodal nature of the inspection process (e.g., assessing the usefulness of the website search engine), limits the applicability of existing approaches.


In this paper, we address the problem of automating the assessment of institutional websites by introducing the Web Automatic Investigator (WAI), an agentic framework developed at the Central Bank of Italy for the automated regulatory analysis of institutional websites. 
Our framework analyzes a given website, through the lens of the provided regulatory checklist, using two main core components: (i) an intelligent scraper that builds a unified representation of each investigated website; and (ii) a set of agentic pipelines designed to answer the compliance checklist while handling the heterogeneous nature of websites through interactive navigation and reasoning over the website content.

More specifically, the first component performs a browser-based crawling of the target domain, capturing all downloadable and dynamic content, which are then organized into a unified multimodal representation, along with a graph-based model of the website pages.
\\
The agentic pipelines operate on top of this shared representation, decomposing each regulatory checklist item into a sequence of coordinated subtasks handled by specialized AI agents. 
For each checklist item, the pipeline produces a quantitative compliance score that reflects the degree to which the website satisfies the corresponding regulatory requirement. The score is accompanied by qualitative supporting evidence that justifies the assessment. For example, when evaluating transparency obligations for a specific product, the evidence may include a screenshot of the relevant transparency section along with its URL. Figure~\ref{fig:arch} provides an overview of the WAI architecture.


We empirically evaluate the WAI framework on a sample of real institutional websites, including 14 supervised entities (i.e., 7 banks, 2 payment institutions (PIs), 1 electronic money institution (EMI), and 4 non-bank credit institutions). We evaluate the framework by comparing the generated checklist answers against ground-truth annotations produced by domain experts and complement this evaluation with an end-user usability study. Our results confirm that WAI can effectively support the supervision of institutional websites, substantially reducing the time required for the assessment.

The main contributions of this work can be summarized as follows:
\begin{itemize}
   \item we \textbf{propose WAI}, a novel agentic framework designed to automate the assessment of institutional websites against a supervisory checklist, producing both quantitative compliance scores and qualitative supporting evidence to ensure transparency and explainability of the resulting assessments;
    \item we \textbf{design an intelligent scraper} that constructs a unified multimodal representation of institutional websites along with a graph-based model of the website structure;
    \newpage
    \item we \textbf{develop a set of agentic pipelines} that operate over the multimodal representation and dynamically interact online with the ``live'' website to address each item in the supervisory checklist;
    \item we \textbf{validate WAI} empirically on a heterogeneous set of real institutional websites, complemented by an end-user study with domain experts, demonstrating the applicability and effectiveness of the framework in a real SupTech setting.
\end{itemize}

The remainder of the paper is organized into four sections. Section~\ref{sec:new_wai_arch} introduces the WAI framework, with its two main components: the crawling module discussed in Section~\ref{wai_crawl} and the agentic pipelines introduced in Section~\ref{pipe}. Section~\ref{exp} reports the experimental evaluation, while Section~\ref{related} discusses the most relevant related work. Section~\ref{conclusion} concludes the paper.

\section{WAI Framework}\label{sec:new_wai_arch}
\begin{figure}
  \centering
  \includegraphics[width=\linewidth]{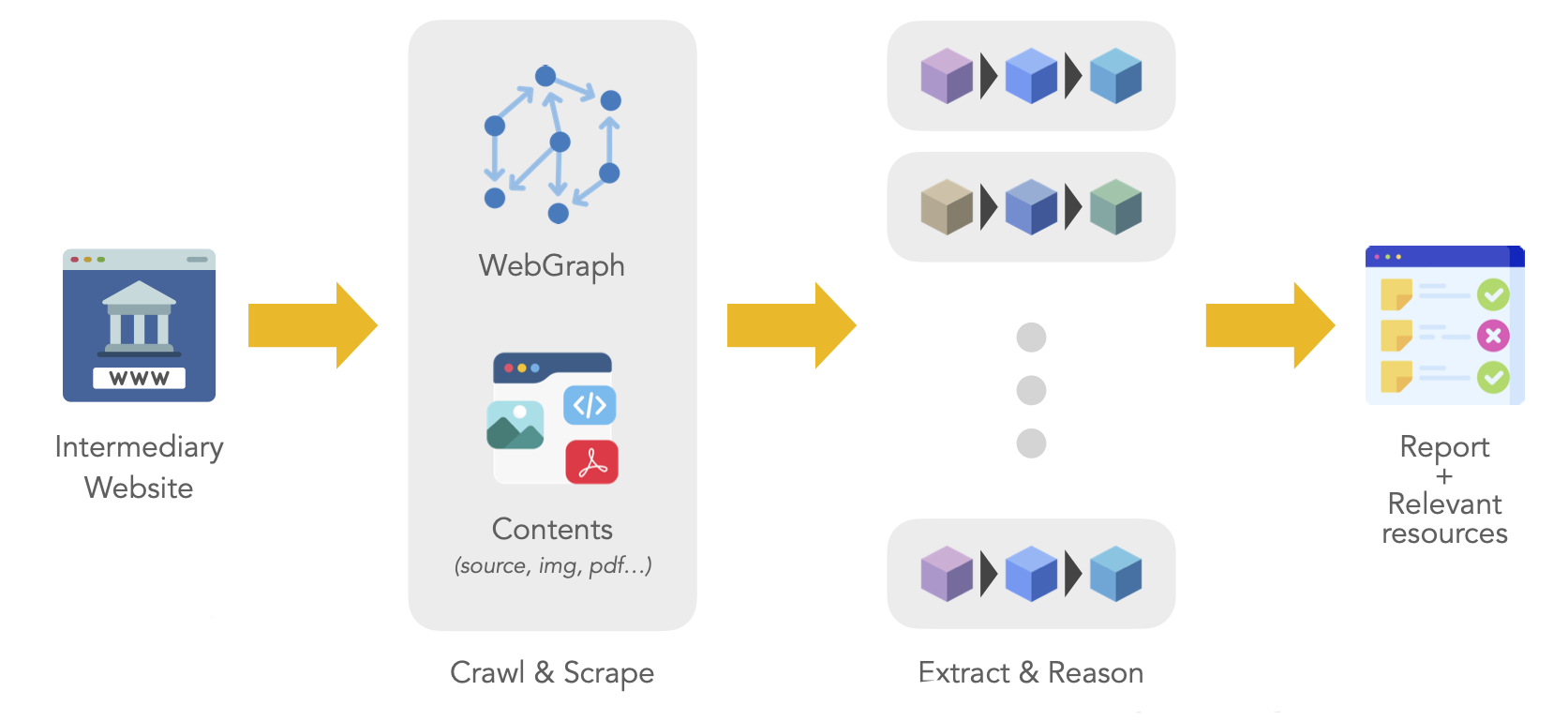}
    \caption{Sketch of the WAI framework architecture.}
  \label{fig:arch}
\end{figure}

In this section, we introduce the WAI framework --- shown in Figure~\ref{fig:arch} --- along with its two main building blocks. 
%
The first component, namely the \textbf{Crawl \& Scrape} module, performs a browser-based crawling of the entire target website capturing all downloadable content, including HTML sources, full-page screenshots, and PDF documents. The extracted data is then organized into a unified multimodal representation, which comprises textual, visual, and metadata layers, along with a graph-based model of the website. 
The second component, the \textbf{Extract \& Reason} module, consists of a set of agentic pipelines designed to automatically compile a supervisory regulatory checklist. Each pipeline processes and reasons over the website representation produced by the first component, solving the checklist tasks through multiple heterogeneous agents. Agents are either \textit{interactive agents}, \textit{pattern-matching agents}, or \textit{LLM-based agents}. Finally, for each checklist item, the pipelines produce a quantitative compliance score reflecting the degree to which the website satisfies the corresponding regulatory requirement, along with qualitative supporting evidence.

Finally, a web-based dashboard reports the compliance scores and their associated evidence (see Figure~\ref{fig:dash}), enabling supervisors to efficiently inspect and audit the results.

\subsection{Crawl \& Scrape: Multimodal Representation of Institutional Websites}\label{wai_crawl}
WAI represents each institutional website as a structured graph of webpages. Each webpage is represented as a multimodal entity that combines textual content, visual information, and metadata.
The website representation is constructed through an extensive browser-based crawling phase and enriched by processing static resources collected along the crawl. This results in a unified and structured representation that serves as input to the agentic pipelines.

\paragraph{\textbf{Browser-Based Crawling and Content Acquisition.}} The construction of the website representation is initiated through an automated exploration of the target domain performed by a headless browser, orchestrated via Playwright
\citep{playwright}.
Unlike simple HTTP crawlers, this approach enables WAI to correctly handle dynamically generated content, client-side rendering, pop-ups, and interactive elements, thus supporting a more complete and faithful coverage of modern websites.

The crawling process follows a breadth-first traversal strategy over the target domain, systematically visiting all reachable webpages. On each webpage, WAI executes a standardized acquisition procedure. First, obstructive elements that prevent interaction with the underlying content, such as pop-ups, are automatically dismissed. Then, the system retrieves the HTML source code, captures a full-page screenshot and collects all outgoing hyperlinks, distinguishing between internal pages, external domains and static resources. Selected static resources are also acquired during the crawling process: in the current implementation, WAI focuses on PDF documents, as they often contain transparency documentation and contractual terms. PDF documents are downloaded either through the browser or via direct HTTP requests, depending on how the resources are exposed by the website.
Out-of-domain pages are also visited with a similar acquisition procedure, but with the sole purpose of extracting their main textual and visual information, whereas hyperlinks and static resources are not collected further.
To ensure termination and prevent infinite crawling caused by dynamically generated URLs and parameter variations, WAI adopts a deduplication mechanism based on content-level hashing.

The acquired HTML content is subsequently processed to separate the main body from navigational elements, such as the header and footer sections. The textual content is then extracted and converted into a Markdown format using \textit{html2text} 
\citep{html2text}.
Textual content is extracted also from PDF documents, using \textit{PyMuPDF} 
\citep{pymupdf}.
When direct text extraction fails, e.g. in image-based or scanned documents, or in files with non-standard encodings, WAI falls back on OCR using \textit{pytesseract} 
\citep{tesseract}.
Simple heuristics on font size and position are applied to identify the document title, which helps in subsequent classification and retrieval steps.

\paragraph{\textbf{Page-level representation.}}
The multimodal representation of a webpage is organized into three complementary layers, each capturing a distinct aspect of the page content and context:
\begin{itemize}
\item the {\em textual layer} aggregates textual content extracted from HTML pages and linked PDF documents;
    \item the {\em visual layer} consists of full-page screenshots and selected visual crops, captured either after page loading or following interactions with interface elements;
    \item the {\em metadata layer} includes several attributes collected during the crawling process, such as the URL and its aliases, the distance from the homepage, indicators of the presence of obstructive elements, the anchor text of incoming hyperlinks, and other contextual information.
\end{itemize}
Each layer is used across one or more agentic pipelines. The visual layer is inspected by visual agents to assess the layout properties and the presence or prominence of specific interface elements. The textual and metadata layers support a wide range of tasks, including page filtering and classification, information extraction, and multiple forms of content-based compliance assessment. 

\paragraph{\textbf{WebGraph and Site-Level Embedding.}}
Beyond page-level content, WAI maintains an explicit structural representation of each website in the form of a directed graph, referred to as a \textit{WebGraph}. In this representation, nodes correspond to webpages discovered during the crawling phase, while directed edges encode hyperlink relationships between pages. The WebGraph is constructed and managed using \textit{NetworkX}
\citep{networkx}.

A set of graph-level statistics is computed to obtain a compact characterization of the website topology; this set includes the number of nodes and edges, the maximum depth from the homepage, the average out-degree, and graph density. These descriptors are combined into a fixed-length vector that serves as a lightweight site-level embedding. Although intentionally simple, this embedding enables basic exploratory analyses such as projecting websites into low-dimensional space, identifying structural outliers, e.g., exceptionally shallow or overly complex websites, and grouping websites with similar navigational structures.
In the current implementation, these features are primarily used for offline exploratory analysis and to monitor the effectiveness and coverage of the crawling process.
However, the same representation could also be leveraged to adapt agents behavior, e.g., to tune navigation strategies based on identified website profiles.

\subsection{\textbf{Extract \& Reason}: Pipeline-Based Agentic Architecture}
\label{pipe}


The \textbf{Extract \& Reason} module implements an agentic architecture in which each item of the supervisory checklist is mapped to one pipeline. Each pipeline decomposes the corresponding supervisory question into a sequence of coordinated sub-tasks, each handled by a specialized agent. This design improves transparency in the assessment process, making explicit what evidence is collected and used, how each agent derives partial judgments, and how these are ultimately aggregated into a final outcome.

\paragraph{\textbf{Agent Types.}}\label{agentype}
WAI employs more than thirty specialized agents, grouped into three main classes that reflect complementary capabilities and different levels of abstraction:

\begin{itemize}
    \item  \textit{Interactive} agents operate on the live website through the browser interface, simulating typical user behavior across different tasks such as opening menus, following links, using the internal search engine, and traversing theme-specific sections. Their execution is driven by natural-language goals (e.g., ``find the complaints section''), and their output is either a structured answer or plain text, along with a visual trace of the navigation session. These agents are implemented using {\em Browser Use} \citep{browser_use}.

    \item \textit{Pattern-matching} agents carry out pattern-matching on textual artifacts extracted from HTML pages and PDF documents. They implement deterministic checks based on either regular expressions or simple structural heuristics. Among other objectives, they detect contact information, mandatory phrases, expected section titles, and the presence of specific labels in transparency documents. These agents return as a result either a positive or a negative outcome along with text excerpts and a lists of URLs where the patterns were found.

    \item  \textit{LLM-based} agents process complex content, such as transparency documentation or full-page screenshots, to answer questions that require visual or semantic interpretation rather than simple pattern detection. Among others, typical tasks include classifying documents, assessing information disclosure with respect to regulatory requirements, and judging the clarity of rendered page layouts. These agents typically return a yes/no answer with structured judgments that include rationales and references to documents and webpages.
\end{itemize}
The agents' behavior is made tunable via multiple input parameters, in order to promote reuse across websites and pipelines.

\begin{figure}[htp]
  \centering
  \includegraphics[width=0.98\linewidth]{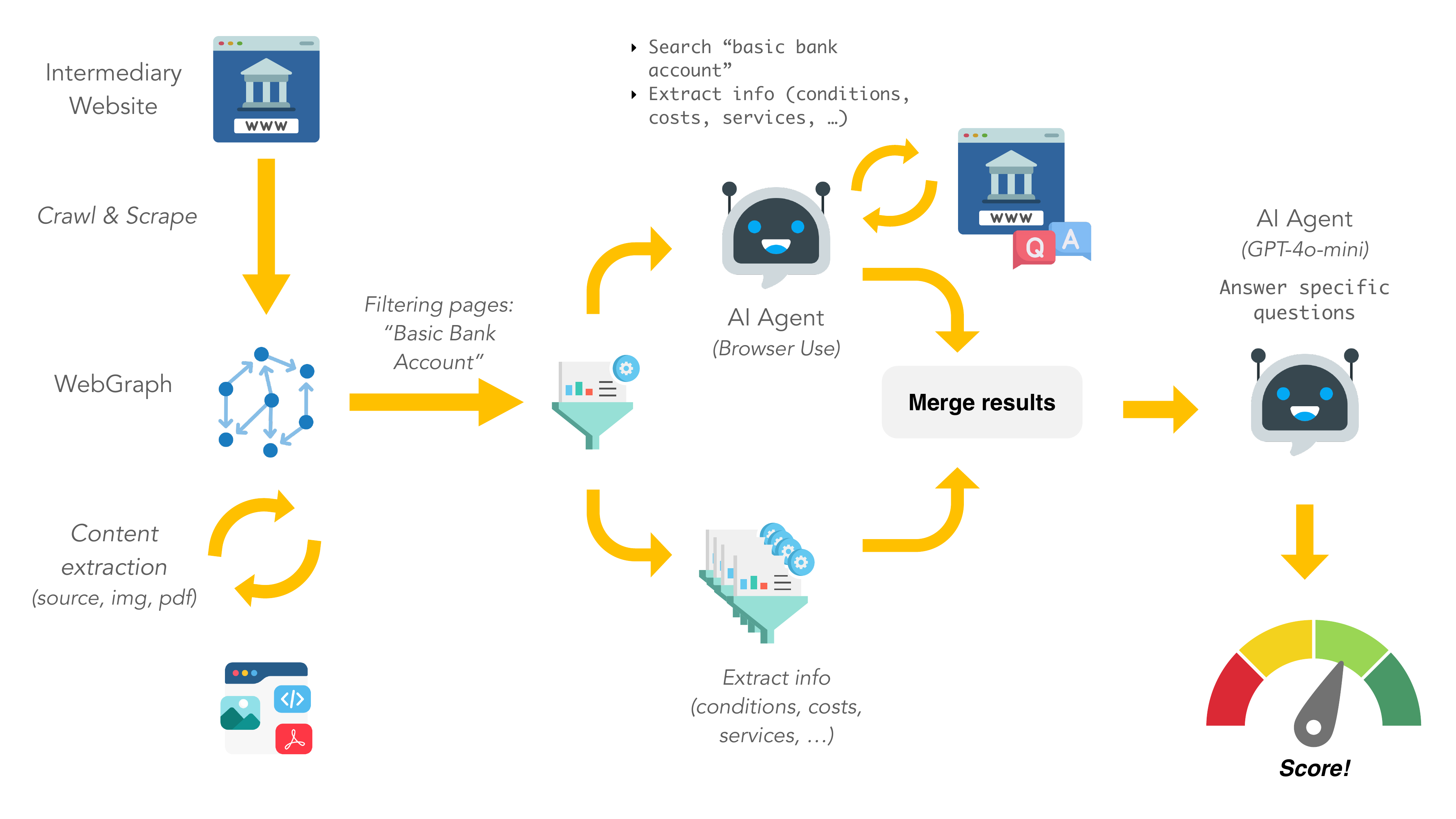}
    \caption{Workflow for the assessment of exposed information on the basic bank account. This task exemplifies how an agentic pipeline, operating on top of the multimodal representation produced by the Crawl \& Scrape module, orchestrates multiple agents to produce a final compliance score for a checklist item.} \label{fig:pipe}
\end{figure}

\vspace{-0.2in}
\paragraph{\textbf{Checklist-Guided Pipelines.}}
Pipelines are structured workflows that orchestrate multiple agents to answer a supervisory question. 
They are implemented based on a common design pattern to support maintenance and extension: a {\em retrieval} phase exploits interactive and pattern-matching agents to identify webpages, PDF documents and text excerpts that are potentially relevant for the question at hand; a {\em reasoning} phase uses LLM-based agents to check the compliance of the retrieved content with the input requirements; then, a {\em scoring} phase consolidates intermediate results into a final judgment and stores supporting evidence. 


Both the retrieval and reasoning phases of a pipeline may follow an ensemble-inspired strategy, employing different types of agents to process the same input or sub-task and jointly contribute to the final outcome.
This redundancy improves robustness and coverage by leveraging the complementary capabilities of the agents. AI agents, while flexible, are inherently non-deterministic and may occasionally produce unreliable outputs. Pattern-matching agents, by contrast, offer more stable and predictable behavior, but tend to be rigid when faced with diverse and complex inputs.


As an example, Figure~\ref{fig:pipe} illustrates a pipeline designed to assess the compliance of the information provided for the offered {\em ``basic'' bank account}.
During the retrieval phase, starting from the WebGraph representation generated by the Crawl \& Scrape component, a pattern-matching agent identifies pages and documents mentioning the basic bank account. The process then follows two parallel paths: one uses an additional pattern-matching agent on the retrieved pages and documents, while the other relies on an interactive agent to collect information by interacting directly with the website.
The output of this phase is a structured collection of heterogeneous data, such us contract terms and included services,
which is then provided during the reasoning phase to an LLM-based agent to assess compliance with regulatory requirements

Other pipeline examples might include a pipeline for \textit{retrieving contact information}, using pattern-matching agents that search for relevant keywords, or a pipeline for \textit{evaluating the possibility of subscribing on-line products/services}, using interactive LLM-based agents that actively attempt to subscribe for such products/services through the analyzed website.

\paragraph{\textbf{Aggregation, Scoring, and Intermediate Evidence.}}
Complex supervisory tasks often require verifying multiple distinct conditions, possibly across several objects, e.g., pages or documents; in addition, pipelines may include parallel paths to improve robustness. Consequently, at various stages of a single pipeline, multiple intermediate outputs may need to be aggregated into a single synthesized result.
Intermediate results are combined using simple aggregation rules, depending on the supervisory question, such as the \textit{any-match}, where the condition is considered satisfied if at least one result is positive, and \textit{all-match}, where all results must satisfy the requirement.

The final output of a pipeline typically consists of: (i) a compliance score based on a codified categorical measuring system; (ii) a short natural-language justification; (iii) a curated set of evidence, including URLs, text snippets, screenshots, and navigation traces.
This design choice is crucial to enable traceability of the performed evaluation as it allows supervisors to inspect how each assessment has been produced.

\begin{figure}[h!]
  \centering
  \includegraphics[width=\linewidth, trim=0 0in 0in 0in, clip]{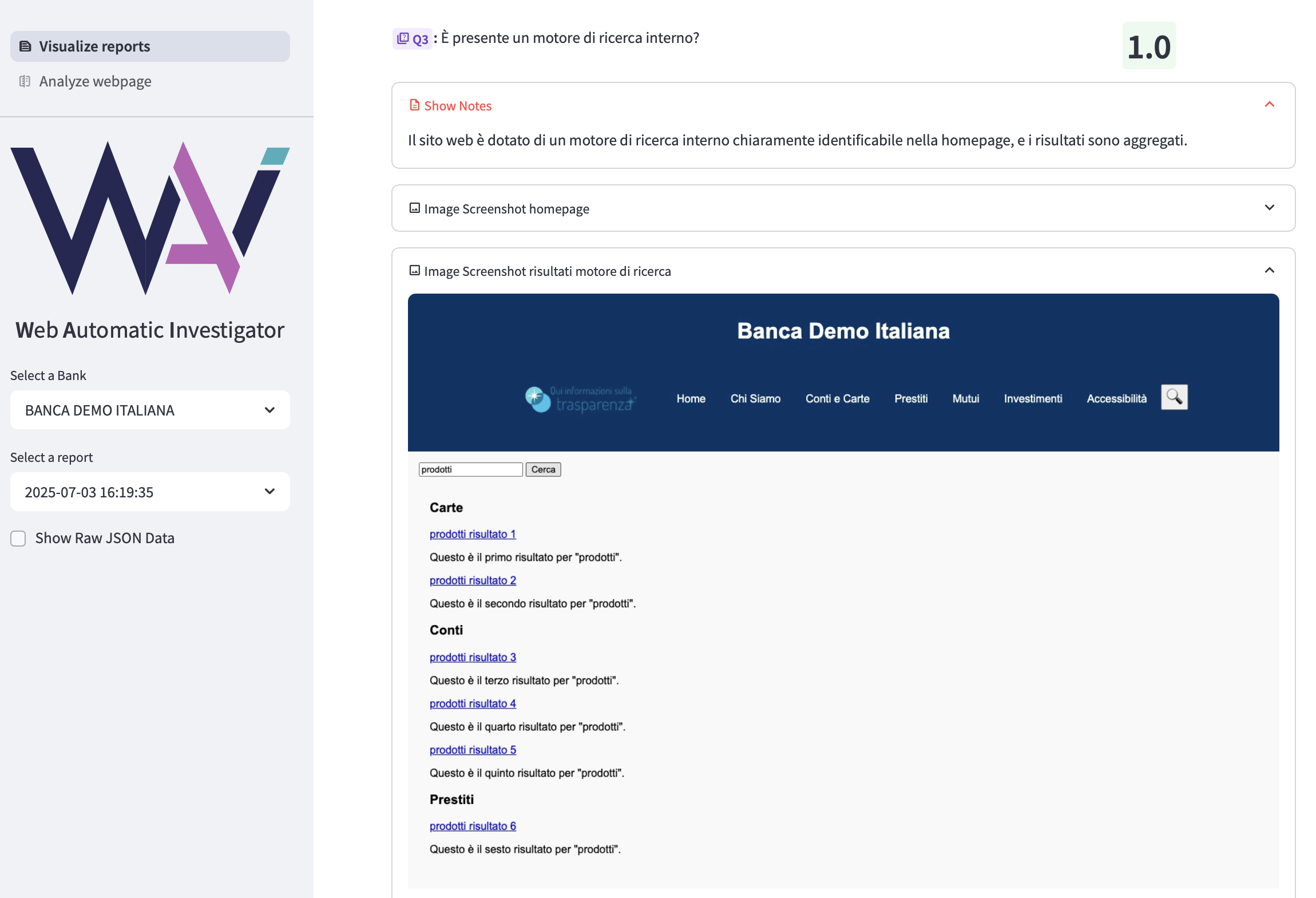}
    \caption{The WAI dashboard, showing the checklist‑based evaluation of a fictitious bank’s website. The snapshot illustrates the assigned evaluation score together with its natural‑language justification and one associated visual evidence.}
    \label{fig:dash}
\end{figure}

\section{Experimental Evaluation}
\label{exp}

The WAI framework has been implemented as a Python prototype application. 
To simplify the evaluation process of the experimental results by domain experts, the prototype is equipped with a web-based interface that enables on-demand analysis of websites and inspection of results (see Figure \ref{fig:dash}).




\textbf{Validation.} The evaluation considered a heterogeneous sample of 14 institutional websites, including 7 banks, 2 payment institutions (PIs), 1 electronic money institution (EMI) and 4 non-bank credit institutions. This sample reflects a wide range of business models and website structures, representative of the target supervision task.

For each website, we considered two different checklists: {\em (i)} one for coherence and usability and {\em (ii)} one for regulatory compliance with transparency-related requirements. Each checklist consists of a set of questions to answer.
An expert team manually answered the two checklists for all the websites in the sample, thus building the {\em ground truth} reference against which WAI’s outputs were qualitatively compared. 


Given the limited sample size and the exploratory nature of the prototype, the evaluation focuses on qualitative agreement against the {\em ground truth} and analysis of errors rather than on a single aggregate numerical metric. For each checklist item, the expert team examined: (i) whether the WAI score matched their own binary or ordinal judgment; (ii) whether the attached evidence (URLs, excerpts, screenshots, navigation traces) was sufficient to understand and correct the automatic decision, if needed.

The results indicate that WAI can approximate expert checklists with a generally good degree of precision, particularly on websites whose structure is relatively homogeneous and aligned with typical banking layouts. For such sites, experts reported that automatic answers for coherence/usability and compliance questions were often consistent with their own judgments and that the associated evidence was adequate to support review and possible adjustments.

On more heterogeneous or atypical websites — especially in the case of some payment institutions and the EMI — the behavior of the pipelines was more inconsistent. In these cases, specific structural features (e.g., unconventional navigation schemes, deep nesting of relevant sections and atypical document organization) occasionally led to incomplete coverage or to misinterpretation by agents, thus resulting in missing or unsatisfactory answers for certain checklist items. These failure cases were documented as candidates for future refinement of crawling strategies, along with content selection heuristics and prompt design.

\textbf{Cost.} In addition to accuracy-related observations, the evaluation also tracked execution time and approximate LLM costs for a subset of runs (OpenAI’s \texttt{gpt-4o} and \texttt{gpt-4o-mini} models were adopted as the main reasoning backends). This information was used to contextualize potential efficiency gains relative to fully manual inspections.

Our experiments show that, for the WAI prototype, the processing time of a single website ranges from fractions of an hour to several hours, depending on the complexity of the website structure and the content volume. Execution times are generally related to the variety and types of services offered, resulting in shorter execution times for small banks and specialized financial entities, while requiring more time and computation to complete the analysis of larger banks with richer offerings.
The average execution time and LLM cost, for different types of supervised entities in the validation sample, are reported in Table \ref{tab:cost}.
Overall, the results suggest that WAI can potentially speed up compliance assessment for a wide range of institutional websites at a reasonable cost.


\begin{table}[h!]
\centering
\begin{tabular}{lcc}
\hline
\textbf{Supervised Entity} & \textbf{Average Execution Time (Hours)} & \textbf{Average LLM Cost (\$)} \\
\hline
Payment Service Provider & 0.26 & 4.56 \\
Small-Medium Bank & 3.29 & 28.03 \\
Large Bank & 16.82 & 193.21 \\
Financial Company & 1.03 & 9.78 \\
\hline
\end{tabular}
\caption{Execution time and average LLM cost by type of supervised financial entity}\label{tab:cost}
\end{table}

\section{Related Work}
\label{related}
Early work on website evaluation has mainly addressed general quality dimensions such as usability, content, appearance, functionality and interactivity, typically in non-regulated domains. \cite{allison2019comprehensive} provide a comprehensive survey and the GoodWeb framework, showing that evaluation criteria and methodologies must be tailored to the specific purpose and context of the use of a website. However, these approaches do not directly address sector-specific regulatory requirements or the need to generate auditable evidence for supervisory decisions.

Supervisory authorities increasingly rely on technological tools to enhance data collection, monitoring, and analytical capabilities, recognizing the potential of automated analysis to increase the coverage and frequency of inspections \citep{world2018spreadsheets, board2020use}. More recently, studies by the BIS (Bank for International Settlements) \citep{prenio2024peering, gambacorta2025making} have stressed that successful SupTech initiatives must move beyond experimentation and integrate into supervisory processes, with attention to explainability, robustness, and institutional constraints. Our work aligns with this view by targeting a concrete use case — website analysis of supervised financial entities for the Central Bank of Italy — and by designing outputs that can be reviewed and corrected by human experts.

Recent advances in multimodal foundation models and web agents are also relevant to our setting. Research on multimodal web navigation shows that realistic interaction with websites benefits from combining textual representations with visual signals, since many interface elements and layout cues are only reliably accessible in rendered form. Current research in the field of web accessibility has focused on the development of scalable audit frameworks that integrate automated checks, multimodal analysis, and human feedback.
These contributions indicate that complex website assessments are better approached through structured workflows and tool orchestration than through single-step prompting \citep{wang2026see, gu2026towards}.


\section{Conclusion}
\label{conclusion}
This paper introduces the Web Automatic Investigator (WAI), an agentic framework developed at the Central Bank of Italy to support supervisors in analyzing institutional websites through the lens of a regulatory checklist, which covers both compliance and usability requirements.
The framework combines a crawling module, which builds a multimodal representation of the entire domain, with agentic pipelines, which tackle the regulatory checklist while handling the dynamic and heterogeneous nature of institutional websites.
%
%
We validated WAI on a heterogeneous sample of 14 institutional websites involving domain experts, who confirmed that WAI effectively supports supervisory activities, substantially reducing the time required for manual inspection.
The experiments also highlight current limitations of the framework when handling atypical website structures and underscore the importance of keeping human experts in the loop to validate results and guide the refinement of the pipelines.
Future work will focus on extending the robustness of the framework to a wider range of website designs, and on exploring the use of site-level structural embeddings, derived from the website graph, for dynamic tuning of pipelines behavior and proactive supervision alerts.
\bibliography{main}         
\end{document}